%% file: main.tex
\documentclass[conference,onecolumn,11pt]{IEEEtran}
\IEEEoverridecommandlockouts
\makeatletter\renewcommand{\footnoterule}{\kern-3pt\hrule\@width 0.4\columnwidth\@height 0.4pt\kern 2.6pt}\makeatother
\usepackage{cite}
\usepackage{amsmath,amssymb,booktabs,graphicx,array,enumitem,float,placeins,threeparttable}
\usepackage{tikz}
\usetikzlibrary{positioning,arrows.meta,calc}
\usepackage[colorlinks=true,allcolors=black]{hyperref}
\graphicspath{{./}}

\title{AI Token Economics:\\A Cross-Layer Cost Model for LLM Inference on\\GPU, Optical, and CXL Memory Infrastructure}
\author{\IEEEauthorblockN{Guang (Kevin) Yuan,
Qisheng (Jensen) Yang\thanks{Corresponding author: Qisheng (Jensen) Yang (yangqs@photoncore.cn).}}
\IEEEauthorblockA{PhotonCore (Beijing) Technology Co., Ltd., Beijing, China\\
\{kevin, yangqs\}@photoncore.cn}}
\hypersetup{pdftitle={AI Token Economics: A Cross-Layer Cost Model for LLM Inference on GPU, Optical, and CXL Memory Infrastructure},
pdfauthor={Guang (Kevin) Yuan, Qisheng (Jensen) Yang}}

\begin{document}

\maketitle

\begin{abstract}
Investment in AI serving infrastructure is justified by two outcomes: the productivity generative AI adds to the economy and the return the infrastructure earns.
Both depend on the token price, which over time must at least cover the cost of producing a token.
We model that cost for large language model inference.

Our cross-layer analytical model expresses the architecture, system, and hardware layers in one set of step-time, throughput, and cost equations, and derives cost per token from annuitized capital, operating expense, and utilization.
Built from DeepSeek's published data, it reproduces the throughput per GPU and cost per token of the DeepSeek-V3/R1 production deployment within about $7\%$.
Against fourteen results from ten other papers, it closely reproduces the KV-quantization, MLA throughput, and CXL latency results and deviates more where a gain depends on the paper's own baseline.
On this GPU baseline, we add an optical processing unit (OPU), a Compute Express Link (CXL) memory pool, and processing-near-memory (PNM), and sweep their design parameters and the cost inputs.

Three findings emerge.
First, cost per token is capital-intensive and falls mainly through fuller use of installed capacity: utilization, GPU price, and service life matter as much as most hardware levers, and the largest savings come from concurrency, prefix caching, and sizing prefill to demand.
Second, each extension is cost-effective only where it relieves the binding term, which the workload's context length and concurrency determine: the OPU on prefill compute, the CXL memory pool on prefix-cache capacity, and PNM on decode bandwidth when decode reads selected KV pages from the pool.
Third, each saving holds only up to a device threshold: the OPU's circuit efficiency, the pool's memory price, and the memory bandwidth available to the PNM processor.
\end{abstract}

\section{Introduction and Contributions}
\begin{figure}[!htbp]\centering
\includegraphics[width=0.825\textwidth]{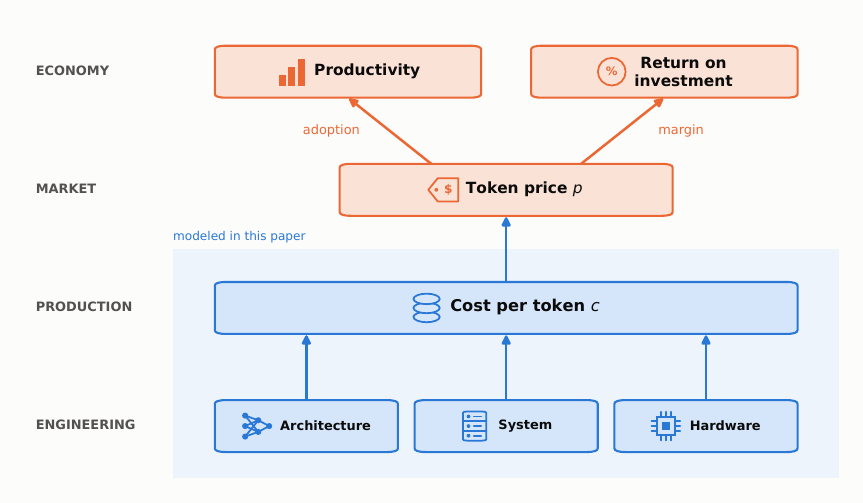}
\caption{The four levels from the outcomes of AI investment to inference engineering; the paper models the levels in blue.}\label{fig:loop}
\end{figure}

Whether the capital flowing into AI serving infrastructure pays off will be decided in two places: in the productivity of the firms that use generative AI, and in the return earned by the data centers that serve it.
The OECD projects the first at 0.4 to 0.9 percentage points of annual labor-productivity growth in the United States over a decade~\cite{filippucci2024oecd}; the second is what the capital invested in data centers earns.
Both depend on the token price, and the price rests on the one quantity that engineering controls: the cost of producing a token. This paper models that cost and traces how it is set.
The chain from these outcomes down to the engineering has four levels (Fig.~\ref{fig:loop}): the economy, where the outcomes appear; the market, where the token price forms; production, which sets cost per token; and engineering, where the architecture, system, and hardware layers change that cost.

Beneath the economy level, productivity gains accrue task by task.
A task shifts to AI when the resulting saving exceeds the token bill, $np$ for $n$ tokens at price~$p$, plus the other adoption costs~$f$.
A lower token price therefore reduces a task's AI cost in proportion to the token share $np/(np+f)$, which is large for token-intensive tasks and small where integration and data costs dominate.

At the market level, the token price links both outcomes to cost.
The pass-through rate, the fraction of a cost change that reaches the price, divides the gain from a cheaper token between buyers and sellers under imperfect competition~\cite{weyl2013passthrough}.
The share passed through broadens adoption, whereas the share retained raises the margin and, with it, the return.
Prices have fallen rapidly: the price of a fixed level of model capability dropped about 1,000-fold in two years~\cite{demirer2026jep}.
Cost per token~$c$ bounds the price from below; because $c$ includes the cost of capital, a price above~$c$ at the assumed utilization earns a return above the cost of capital.
Subsidies, whether on inputs or on price, redistribute the cost of a token without changing it.
We model this cost in the tradition of engineering production functions~\cite{chenery1949engineering} and leave the levels above it (adoption, pass-through, and demand) to future work.
Cost per token is also distinct from cost per completed task, because $n$ varies across models and tasks~\cite{erol2025costofpass}.

At the production level, cost per token equals annuitized capital plus operating expense, divided by throughput.
At the engineering level, two constraints bound the throughput that a dollar of hardware delivers.
Since the end of Dennard scaling, power has limited chip performance~\cite{horowitz2014energy,hennessy2019goldenage}, a constraint we refer to as the \emph{compute-efficiency wall}.
Generating each token streams the weights and the key--value (KV) cache from memory, so memory bandwidth and capacity bind before FLOP/s~\cite{ma2026llmhardware}; this is the \emph{memory wall}.
Software techniques such as mixture-of-experts, quantization, grouped-query and multi-head latent attention, prefill/decode disaggregation, and prefix caching~\cite{zheng2024sglang,qin2025mooncake} reduce the work and bytes per token but leave both walls in place.
Three hardware extensions attack the walls directly and can share one GPU baseline: optical compute offload to the OPU targets the compute-efficiency wall, while CXL memory pooling and PNM target the memory wall, addressing its capacity and bandwidth, respectively.

\begin{table}[!tb]\centering
\caption{Scope of the closest prior work and of this paper}\label{tab:scope}
\footnotesize\setlength{\tabcolsep}{3.5pt}
\begin{threeparttable}
\begin{tabular}{@{}>{\raggedright\arraybackslash}p{7.2cm}cccccccc@{}}
\toprule
 & & & \multicolumn{4}{c}{Hardware} & & \\
\cmidrule(lr){4-7}
Work & Arch. & System & GPU & OPU & CXL & PNM & \$/token & Prod. \\
\midrule
Yuan et al.\ (2024)~\cite{yuan2024llmviewer}; Zhang et al.\ (2024)~\cite{zhang2024llmcompass} & $\sim$ & $\sim$ & \checkmark & $\times$ & $\times$ & $\times$ & $\times$ & $\times$ \\
DeepSeek-AI (2025)~\cite{deepseek2025day6} & \checkmark & \checkmark & \checkmark & $\times$ & $\times$ & $\times$ & \checkmark & \checkmark \\
Erdil (2025)~\cite{erdil2025inference}; Guo et al.\ (2025)~\cite{guo2025syscost}; Kim et al.\ (2025)~\cite{kim2025tcofp8} & $\sim$ & $\sim$ & \checkmark & $\times$ & $\times$ & $\times$ & \checkmark & $\times$ \\
Cho et al.\ (2026)~\cite{cho2026llmservingsim2} & $\sim$ & \checkmark & \checkmark & $\times$ & \checkmark & \checkmark & $\times$ & $\times$ \\
Yang et al.\ (2026)~\cite{yang2026uni3sim} & \checkmark & \checkmark & \checkmark & $\times$ & $\times$ & $\times$ & $\times$ & $\times$ \\
Xu et al.\ (2024)~\cite{xu2024taichi}; Anderson et al.\ (2024)~\cite{anderson2024opticaltransformers}; Zhu et al.\ (2024)~\cite{zhu2024lightening} & $\times$ & $\times$ & $\times$ & \checkmark & $\times$ & $\times$ & $\times$ & $\times$ \\
Tomich et al.\ (2025)~\cite{tomich2025lightcode} & $\times$ & $\times$ & \checkmark & \checkmark & $\times$ & $\times$ & $\times$ & $\times$ \\
Sun et al.\ (2023)~\cite{sun2023demystify}; Li et al.\ (2023)~\cite{li2023pond} & $\times$ & $\times$ & $\times$ & $\times$ & \checkmark & $\times$ & $\times$ & $\sim$ \\
Tang et al.\ (2024)~\cite{tang2024cxlkvcache}; Yang et al.\ (2026)~\cite{yang2026beluga} & $\sim$ & $\sim$ & \checkmark & $\times$ & \checkmark & $\times$ & $\sim$ & $\times$ \\
Park et al.\ (2024)~\cite{park2024attacc}; Kim et al.\ (2025)~\cite{kim2025pnm1m} & $\sim$ & $\sim$ & \checkmark & $\times$ & $\sim$ & \checkmark & $\sim$ & $\times$ \\
Park et al.\ (2024)~\cite{park2024cxlpnm}; Gu et al.\ (2025)~\cite{gu2025cent} & $\sim$ & $\sim$ & $\times$ & $\times$ & \checkmark & \checkmark & $\sim$ & $\times$ \\
\midrule
This paper & \checkmark & \checkmark & \checkmark & \checkmark & \checkmark & \checkmark & \checkmark & $\sim$ \\
\bottomrule
\end{tabular}
\begin{tablenotes}[para,flushleft]\footnotesize
\item Arch.: model architecture enters the results (\checkmark{} both mixture-of-experts and a KV-reducing attention variant, GQA or MLA; $\sim$ one of them). System: serving techniques enter the results (\checkmark{} batching plus at least two of prefix caching, prefill--decode disaggregation, speculative decoding, and request scheduling; $\sim$ batching with at most one). Hardware: devices covered. \$/token: cost per token is derived. Prod.: results are checked against a production deployment. $\sim$ also marks a property that holds only for some works in the row or only in part; this paper checks the GPU baseline against production and the extensions against published results.
\end{tablenotes}
\end{threeparttable}
\end{table}
Prior work treats one level of this chain at a time (Table~\ref{tab:scope}).
Analytical models predict inference throughput and latency from hardware specifications~\cite{yuan2024llmviewer,zhang2024llmcompass}, and cost models add silicon or datacenter total cost of ownership~\cite{erdil2025inference,guo2025syscost,kim2025tcofp8}; each covers a single GPU deployment and is checked against hardware measurements or prices rather than against a production deployment, of which the DeepSeek-V3/R1 report~\cite{deepseek2025day6} is the only public account.
Serving simulators go deeper into the system layer, replaying framework schedulers request by request on modeled hardware~\cite{cho2026llmservingsim2,yang2026uni3sim}, and LLMServingSim~2.0 adds CXL-attached KV caches and processing-in-memory; neither derives cost per token or covers optical compute.
Each hardware mechanism has its own literature, which stops at throughput, latency, energy, or TCO ratios.
Optical computing has advanced from coherent nanophotonic circuits~\cite{shen2017nanophotonic} to large-scale integrated accelerators~\cite{ahmed2025universal}, photonic chiplets at 160\,TOPS/W~\cite{xu2024taichi}, Transformer accelerators and scaling analyses~\cite{zhu2024lightening,anderson2024opticaltransformers}, and compilers for photonic--electronic systems~\cite{tomich2025lightcode}.
CXL memory pooling has measurements on real devices~\cite{sun2023demystify}, a cloud-platform pooling design~\cite{li2023pond}, and KV-cache designs~\cite{tang2024cxlkvcache,yang2026beluga}.
Processing-near-memory serves LLM decode on LPDDR-based CXL devices~\cite{park2024cxlpnm} and in HBM~\cite{park2024attacc}, and has been extended to GPU-free systems~\cite{gu2025cent} and million-token contexts~\cite{kim2025pnm1m}.
To our knowledge, none derives cost per token for all three mechanisms in one pipeline whose baseline is checked against production; this paper occupies the last row of Table~\ref{tab:scope}.
Our contributions are:
\begin{enumerate}
\item \textbf{A unified cross-layer cost model} (Section~\ref{sec:brief-model}).
The architecture, system, and hardware layers act on different terms of a single set of step-time, throughput, and cost equations, so their trade-offs can be resolved within one model.
A parallel-split rule attaches offload devices by dividing the offloadable work so that the GPU and the device finish simultaneously.
\item \textbf{Validation against production and literature} (Section~\ref{sec:brief-val}).
Against DeepSeek-V3/R1's production report, the model matches throughput per GPU and cost per token within about 7\%; we then compare fourteen results on individual mechanisms from ten papers, twelve computed by the model and two fixed by assumption, and report the deviations.
\item \textbf{Cost drivers} (Section~\ref{sec:brief-sens}).
One-at-a-time sensitivity analysis identifies which capital, compute, and KV-cache inputs move cost, and quantifies how much batching and capacity sizing save.
\item \textbf{System-level evaluation of three hardware extensions} (Section~\ref{sec:brief-tech}).
We show where optical offload, CXL memory pooling, and PNM reduce cost per token, by how much, and under which device assumptions.
\item \textbf{An interactive web application} (Section~\ref{sec:brief-app}).
The application reproduces published setups, recomputes throughput, latency, and cost as inputs change, and compares configurations against a user-selected baseline.
\end{enumerate}

\section{Modeling}\label{sec:brief-model}

\begin{figure}[!htbp]\centering
\includegraphics[width=0.8\textwidth]{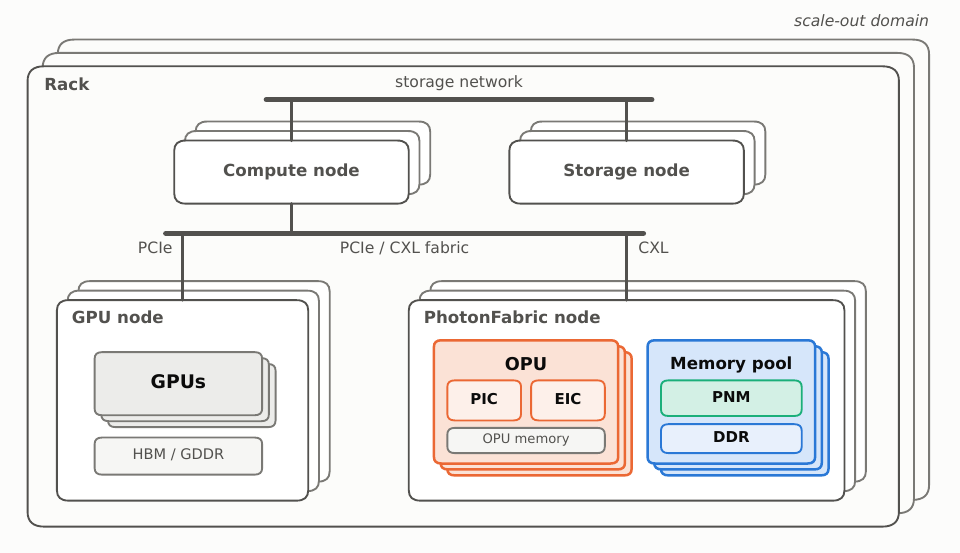}
\caption{The modeled system, with the extensions in color. A compute node reaches the GPU node over PCIe, a storage node over the storage network, and a PhotonFabric node, holding the OPU and the CXL memory pool, over CXL. One rack is drawn; stacked copies denote multiplicity, and the racks form the scale-out domain.}\label{fig:arch}
\end{figure}

We model a GPU serving cluster with three attached extensions (Fig.~\ref{fig:arch}): the OPU, comprising photonic (PIC) and electronic (EIC) dies and used by GPUs during prefill; a CXL memory pool, one in each rack, situated between high-bandwidth memory (HBM) and solid-state drives (SSDs) on the same CXL link as the OPU; and PNM, an optional block within the pool's controllers. A compute node holds the CPUs and host memory and reaches the GPU node over PCIe and the extensions over the CXL link. Following DeepSeek's nodes~\cite{zhao2025deepseekv3hw}, each GPU has a 400\,Gb/s NIC on the scale-out network that carries all-to-all traffic, and the compute node has one 400\,Gb/s NIC on a separate storage network that reaches the storage node holding the SSD cache. All GPUs share the pools in two tiers: a GPU reads its own rack's pool over the CXL link and the pools of other racks over the scale-out network. The OPU and the pool have no direct link to a GPU and may share one PhotonFabric node; the GPUs are unchanged. We price both extensions per GPU and size the pool per decode GPU; the number of PhotonFabric nodes follows from the OPU count and memory capacity, and their enclosure and switch are not priced. The SSD cache enters only through its measured hit rate: its capacity is implied by that rate, its hits are read back into HBM over the storage network, whose 400\,Gb/s node port gives about 6~GB/s per GPU, overlapped with prefill compute (the read adds 19\,ms to TTFT and nothing to cost; reading serially instead adds 3\% to cost), and its cost is not itemized beyond the all-in GPU price. The scale-out domain holds many such racks, drawn as the stacked copies; the model counts them through the GPU totals in Eq.~\eqref{eq:tokens}. Section~\ref{sec:brief-tech} analyzes each extension; this section develops the shared step-time and cost equations.

We build the model in four steps: (i) reproduce baseline system performance from hardware, deployment, and kernel measurements; (ii) derive the baseline cost; (iii) add each hardware extension as a term in the step-time equation; and (iv) compute the resulting performance and cost.
Section~\ref{sec:brief-val} validates the first two steps against DeepSeek's production report; the last two depend on device parameters, which Section~\ref{sec:brief-tech} specifies and varies.
At the top level, cost per token, in dollars per million output tokens (\$/Mtok), is the effective hourly cost of a GPU divided by the tokens it produces per hour:
\begin{equation}
\$/\text{Mtok}_{\text{out}}=\frac{\big(\text{capex}_h+\text{opex}_h\big)/\text{util}}{\text{tokens per GPU-hour}}\times10^6,
\label{eq:cost}
\end{equation}
where capex is amortized as an annuity with annual payment $\text{capex}\cdot r/(1-(1+r)^{-L})$ at $r=8\%$ over $L=4$ years, a finite-life form of the user cost of capital~\cite{jorgenson1963capital}.
Opex comprises electricity (\$0.08/kWh at a power usage effectiveness of 1.25), colocation (\$150/kW-month), and operations (4\% of capex per year).
For an H800 priced at \$30,000 and drawing 1.28\,kW, capex and opex together amount to \$1.56 per hour.
The utilization term is billable utilization, set to 70\%; dividing by it allocates the cost of idle capacity to billed output and yields \$2.23 per billed GPU-hour.
The price, the rate, the service life, and the utilization are our assumptions rather than published figures; Section~\ref{sec:brief-sens} shows the effect of the price, the life, and the utilization.
Equation~\eqref{eq:cost} is thus an average cost in the sense of engineering production functions~\cite{chenery1949engineering}: the numerator prices the inputs at stated rates, and the denominator is the output that engineering relationships permit.

We derive the denominator, tokens per GPU-hour, in three stages: step time, replica output rate, and normalization by GPU count.
First, the kernel classes within a decode step at batch size~$B$ execute sequentially.
Attention takes its KV-read time plus its compute time, and matrix multiplication takes the greater of its weight-read and compute times.
Small kernels consume a fixed fraction, and a fraction~$\rho$ of the all-to-all communication overlaps with computation:
\begin{equation}
\begin{split}
T_{\text{step}}(B)={}&T_{\text{attn}}^{\text{mem}}+T_{\text{attn}}^{\text{comp}}+T_{\text{small}}\\
&+\max\!\big(T_{\text{mm}}^{\text{mem}},\,T_{\text{mm}}^{\text{comp}}\big)+(1-\rho)\,T_{\text{comm}}.
\end{split}
\label{eq:step}
\end{equation}
Second, a decode replica of $n_d$ GPUs completes $B$ requests every $S_{\text{out}}/a$ steps, where $S_{\text{out}}$ is the output length and $a$ is the number of tokens accepted per step ($a=1$ without speculative decoding).
Under prefill/decode disaggregation, the replica is paired with $x$ prefill replicas of $n_{\text{pf}}$ GPUs each, and $T_{\text{pf}}$ is the prefill time for the $S_{\text{in}}(1-h)$ input tokens not served from the prefix cache, where $h$ is the cache hit rate:
\begin{equation}
\text{rate}=\frac{a\,B}{S_{\text{out}}\,T_{\text{step}}},\qquad x=\text{rate}\cdot T_{\text{pf}}.
\label{eq:rate}
\end{equation}
Third, converting the request rate into output tokens per hour and dividing by the total number of GPUs yields the denominator of Eq.~\eqref{eq:cost}:
\begin{equation}
\text{tokens per GPU-hour}=\frac{3600\,S_{\text{out}}\,\text{rate}}{n_d+x\,n_{\text{pf}}},
\label{eq:tokens}
\end{equation}
where $B$ is set to the throughput-optimal concurrency~$B_{\text{opt}}$ under continuous batching with a paged KV cache~\cite{kwon2023vllm}, the batch size that maximizes throughput subject to the time-per-output-token (TPOT) and time-to-first-token (TTFT) limits and to the KV cache fitting within HBM.
This is the latency-constrained operating point of Pope et al.~\cite{pope2023scaling} and the goodput objective of DistServe~\cite{zhong2024distserve}.
We evaluate each configuration at its own $B_{\text{opt}}$ because the extensions act partly by shifting it.

The architecture, system, and hardware layers enter these equations at different points.
The architecture layer sets the per-token volumes in Eq.~\eqref{eq:step}: the active parameters per token under MoE fix the weight reads and compute in $T_{\text{mm}}$, and the KV size under GQA or MLA fixes $T_{\text{attn}}^{\text{mem}}$.
The system layer sets $a$, $h$, $x$, and $B$ in Eqs.~\eqref{eq:rate}--\eqref{eq:tokens} through speculative decoding, prefix caching, disaggregation, and batching, respectively.
The hardware layer sets the throughput, bandwidth, and memory capacity behind each term, together with the prices in Eq.~\eqref{eq:cost}; the extensions of Section~\ref{sec:brief-tech} enter here.

Offload devices enter the step time through a parallel-split rule.
When a device of throughput~$O$ processes a fraction~$f$ of the offloadable FLOPs~$W$ in parallel with a GPU of throughput~$G$, the time to complete the offloadable work is
\begin{equation}
T(f)=\max\{(1-f)\,W/G,\ f\,W/O\},
\label{eq:compose}
\end{equation}
which is minimized at $f^\ast=O/(G+O)$, where the two finish simultaneously.
Data transfer to the device enters as a separate term.

All results use a single baseline, the published DeepSeek-V3/R1 production deployment~\cite{deepseekv3_2024,deepseek2025day6}, except the PNM analysis, which requires a longer workload with sparse attention.
The deployment runs H800 GPUs in expert-parallel groups of 4 nodes (32 GPUs) for prefill and 18 nodes (144 GPUs) for decode, with 4,383 input and 1,211 output tokens, a 56.3\% cache hit rate, multi-token-prediction speculative decoding~\cite{zhao2025deepseekv3hw}, and a 50\,ms TPOT limit (Section~\ref{sec:brief-val}).

\section{Validation}\label{sec:brief-val}
We validate the model against DeepSeek's production report on DeepSeek-V3/R1 serving (Table~\ref{tab:brief-val}).
We build the baseline in three steps from published sources, comparing performance metrics first and cost last.
Each step models a mechanism rather than fitting its outcome: kernel efficiencies are taken from DeepSeek's library benchmarks, the kernel sequence and communication overlap from its profiler traces, and the workload parameters from the report, so no parameter is tuned to the throughput or cost under comparison.
Where a setting is unpublished, we state it as our assumption: the 50\,ms TPOT limit and the 0.5\,ms per-step overhead here, and the cost inputs in Section~\ref{sec:brief-model}.
\begin{table}[H]\centering\footnotesize
\caption{Model against DeepSeek's production report}\label{tab:brief-val}
\begin{threeparttable}
\begin{tabular}{@{}lrrr@{}}
\toprule
Quantity & Published & Model & Dev. \\
\midrule
Prefill tok/s per node (computed) & 32.2k & 34.5k & $+7\%$ \\
Per-user speed (tok/s) & 20--22 & 20.0 & --- \\
Decode concurrency per GPU & 88 & 99 & $+13\%$ \\
Decode tok/s per node & 14.8k & 15.9k & $+7\%$ \\
Fleet tok/s per GPU & 1,072 & 1,148 & $+7\%$ \\
\$/Mtok(out) at \$2 per GPU-hour & 0.518 & 0.484 & $-7\%$ \\
\bottomrule
\end{tabular}
\begin{tablenotes}[para,flushleft]\footnotesize
\item Dev.: the model value relative to the published value.
\end{tablenotes}
\end{threeparttable}
\end{table}

The first step takes the hardware and deployment from the report~\cite{deepseek2025day6}: H800 GPUs, prefill groups of 4 nodes and decode groups of 18, FP8 matrix multiplications with BF16 attention and KV cache, and prefill batches of 16,384 tokens per GPU.
We add speculative decoding that verifies two positions per step and accepts 1.8 tokens, following the $1.8\times$ generation speedup reported for DeepSeek-V3~\cite{zhao2025deepseekv3hw}; neither source states whether the production service used it.
The report's node count varies in increments of 30 nodes, which we interpret as 12 prefill nodes (three groups) and 18 decode nodes (one group) per increment, plus 8 always-on prefill nodes.
This split reproduces the prefill and decode node totals implied by the report's token volumes.

The second step fixes the kernels.
Matrix-multiplication efficiency versus batch size, attention throughput and memory bandwidth, and all-to-all bandwidth are derived from DeepSeek's published library benchmarks; the kernel sequence, small-kernel overhead, and communication overlap (0.91 in prefill, 0.64 in decode) are extracted from its profiler traces~\cite{deepseekprofile2025}.
Because these traces informed the model, agreement at the kernel level is a consistency check rather than an independent test.

The third step applies the production parameters (cache hit rate 56.3\%, input-to-output ratio 3.62, average KV length 4,989): the model requires 8.2 prefill nodes per 18 decode nodes, against 12 deployed, which indicates that the published prefill throughput per node reflects load rather than capacity. On the deployed structure, with three prefill groups per decode group held fixed, the model's throughput exceeds the report by $7\%$, and at the report's \$2 per GPU-hour, cost is $7\%$ lower. At our \$2.23 per GPU-hour, the same run costs \$0.540, $4\%$ above the reported \$0.518. Concurrency per GPU is $13\%$ higher solely because the report's figure equals decode throughput divided by per-user speed: $7\%$ higher throughput at $5\%$ lower speed (20.0 versus 21\,tok/s, where 20.0 is our 50\,ms TPOT limit rather than a prediction).

The rows share one error source rather than forming independent tests: the prefill and fleet rows carry the $7\%$ decode deviation, and cost at a given GPU price is the reciprocal of fleet throughput. The decode figure depends on our 50\,ms limit. At 45 or 55\,ms the decode deviation becomes $+0.1\%$ or $+12\%$, and on the deployed structure the cost deviation at the report's \$2 price moves from $-7\%$ to $0\%$ or $-11\%$. Prefill capacity is not validated, because the report gives prefill throughput under production load rather than at capacity. This matters because the OPU and the CXL memory pool act mainly on prefill.

Beyond DeepSeek's system, we compare the model with fourteen mechanism-level results from ten published papers (Table~\ref{tab:brief-lit}).
Two of these do not test the model and are excluded from the count: the CXL prefix-cache saving, which is set by an assumed hit rate of 0.9, and the GQA KV size, which matches by construction.
\input{tab-lit}

Every computed effect with a published comparison has the correct sign. Of ten computed results with published numbers, five lie within a factor of two (e.g., KIVI 2-bit throughput: $3.42\times$ versus $2.35$--$3.47\times$~\cite{liu2024kivi}), and five deviate further.
The largest deviations are DistServe's 20\,ms disaggregation gain ($1.05\times$ versus $7.4\times$~\cite{zhong2024distserve}) and Splitwise's at 50\,ms~\cite{patel2024splitwise}, both measured in a metric and against a baseline that differ from ours: goodput counts only requests meeting both latency limits, and our colocated baseline already employs chunked prefill.
Smaller gaps trace to the published metric rather than the mechanism: KIVI keeps a full-precision residual window and quantization metadata that our $8.0\times$ batch limit omits, Erdil's exponent describes a frontier re-optimized at each bandwidth where ours sweeps HBM bandwidth on one deployment, and Mooncake's $+525\%$ is a simulation result. The MLA KV-cache discrepancy ($97.8\%$ versus $93.3\%$) remains unexplained.

The validation extends only as far as the available data.
No published optical system reports LLM serving results; the CXL memory pool is validated only through published ratios, and PNM only against a single vendor demonstration.
Utilization, capital rate, service life, maximum hit rate, and reuse window remain stated assumptions.

\section{Cost Sensitivity Analysis}\label{sec:brief-sens}
The sensitivity analysis and the case studies use the validated DeepSeek-V3/R1 deployment as the baseline, with one change: prefill capacity is sized to demand rather than in whole groups.
Decode already runs at its throughput-optimal concurrency, so the deployed structure's only slack is the prefill capacity added in coarse steps, which a large fleet can match to demand, so that each result below reflects its own effect rather than this slack.
Savings from extensions that cut prefill compute therefore assume that prefill capacity can shrink with demand.
This baseline costs \$0.456 per million output tokens at our bottom-up ownership cost (\$2.23 per GPU-hour at 70\% utilization, an assumption; at 60\% or 80\%, cost changes by $+17\%$ or $-12.5\%$). This is 16\% less than the deployed baseline (\$0.540), which is more expensive solely because capacity is added in coarse steps, pairing 3 prefill groups with each decode group where the model requires 2.06, leaving 31\% of prefill capacity idle.

The baseline already exploits three software cost levers.
Speculative decoding reduces cost by 14\%.
The 56.3\% cache hit rate lowers cost by 25\% (from \$0.605) and reduces the GPU prefill share from 48\% to 31\%.
Serving 99 concurrent requests per GPU rather than one reduces cost ninefold by amortizing fixed cost.
The last lever and the 16\% saving from demand-sized prefill capacity are both capacity-utilization gains: fixed cost is spread over more output, and a large fleet can match indivisible capacity units more closely to demand~\cite{manne1961capacity}.
Both gains describe a single fleet in the short run; they are not estimates of long-run economies of scale~\cite{stigler1958scale}.

\begin{figure}[!htbp]\centering
\includegraphics[width=0.72\textwidth]{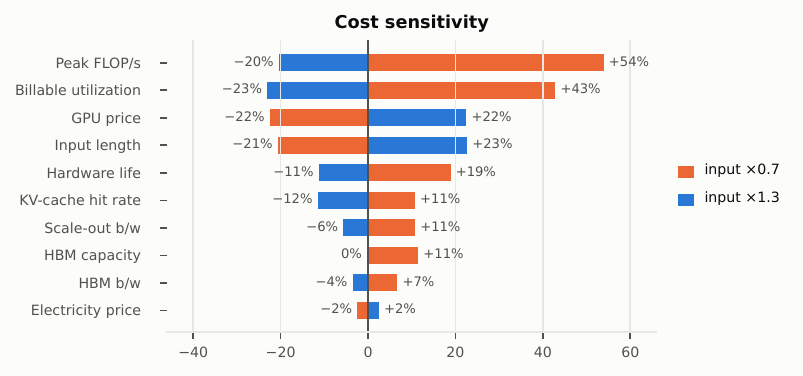}
\caption{One-at-a-time sensitivity of cost per million output tokens at the baseline. Each input is scaled by 0.7 or 1.3, except hardware service life, which is set to 3 or 5 years; bars show the resulting change in cost.}\label{fig:sens}
\end{figure}

Fig.~\ref{fig:sens} varies one input at a time and reveals three patterns.

First, cost at the baseline is capital-intensive: utilization, GPU price, and service life affect cost as strongly as most hardware levers, whereas electricity changes it by less than 3\%.

Second, compute is the strongest hardware lever at the baseline, exceeding scale-out bandwidth, HBM capacity, and HBM bandwidth, for two reasons: matrix multiplication at decode batch sizes operates at approximately one-quarter of peak FLOP/s, and speculative decoding doubles the positions computed per step.
Compute is thus the binding term at the baseline, and it is the term that optical offload relieves in Section~\ref{sec:brief-tech}.

Third, the two KV-cache rows motivate different extensions.
Hit rate depends on the capacity of the cache tier (SSD or CXL memory pool) rather than on HBM: the reusable KV of 151\,GB per GPU (300\,s reuse window, Section~\ref{sec:brief-tech}) exceeds the 80\,GB of HBM available per GPU.
Scaling hit rate by $1.3\times$ saves 12\% of cost; scaling by $0.7\times$ increases it by 11\%.
HBM capacity matters only when it binds: reducing HBM by 30\% increases cost by 11\%, but adding 30\% yields no benefit, because the baseline's batch stops growing at the 50\,ms latency limit before memory is full.
In our model, hit rate therefore motivates a CXL memory pool used as cache, whereas KV overflow to a pool, or to PNM, adds capacity that pays only when memory rather than latency binds the batch; longer contexts and higher concurrency move a workload toward that regime (Section~\ref{sec:brief-tech}).

\section{Architecture Extensions for Cost Optimization}\label{sec:brief-tech}
Each hardware extension targets a different term of the step-time equation, and the three can be combined (Fig.~\ref{fig:arch}).
Optical offload addresses the compute-efficiency wall by relieving prefill compute, whereas CXL memory pooling (capacity) and processing-near-memory (bandwidth) address the memory wall.
For each extension, we describe the mechanism, how we model it, and the key assumptions, and then report the cost result, its sensitivity, and the conditions under which the extension is cost-effective.

\begin{figure}[!htbp]\centering
\includegraphics[width=0.92\textwidth]{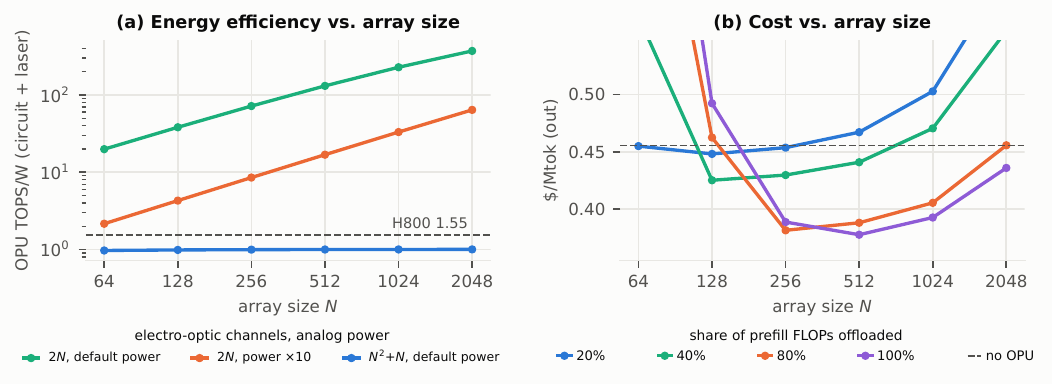}
\caption{Optical compute offload on the baseline. (a) TOPS/W of the OPU core (circuit and laser) against array size for two designs, with channels growing linearly in array size and with a modulator per weight, at the default analog power and at $10\times$; the dashed line marks the H800. (b) Cost against array size, one line per share of prefill FFN and attention FLOPs offloaded; the dashed line marks the baseline without the OPU, and lines are clipped at the top of the plot.}\label{fig:opu}
\end{figure}

\smallskip\noindent\textbf{Optical compute offload (OPU).}
The OPU multiplies matrices in the analog optical domain and promises far higher TOPS/W than a GPU~\cite{xu2024taichi,ahmed2025universal,zhu2024lightening}. We add an optical term to the step-time equation, split work by the parallel rule of Eq.~\eqref{eq:compose}, and price the unit bottom-up.
We attach one unit to each prefill GPU over the host port it shares with the pool (64\,GB/s); the unit offloads FFN and attention matrix multiplications at 50\,GHz.
Since no baseline design is established, we evaluate a 4-bit array with directly modulated sources and top injection, and consider a continuous-wave source, side coupling, and higher precision as alternatives.
Electro-optic channels grow linearly with array size while operations grow quadratically, so efficiency rises with size, whereas a design with a modulator per weight stays near 1\,TOPS/W, below the GPU's (Fig.~\ref{fig:opu}a).
Channel powers are our estimates from published transceiver and converter surveys~\cite{qi2025dwdm,caragiulo2020dacsurvey}; we size the laser by a photon budget at a 30\% wall-plug efficiency, a target above the 16\% reported for III-V-on-silicon lasers~\cite{vaskasi2022wallplug}.
We take $256\times256$ as the design point: its 6.6\,POPS core (circuit and laser) draws 91\,W, or 72\,TOPS/W; with the electronic die for non-matrix operations, memory, and die-to-die links, the unit draws 145\,W (45\,TOPS/W) and costs \$5,200, of which the laser accounts for 18\%. The laser and channel parameters remain unmeasured.

Fig.~\ref{fig:opu}b prices laser power and hardware with the unit on the 64\,GB/s host link.
Cost is U-shaped in array size. $256\times256$ reaches $-16\%$ at 80\% offload of prefill FFN and attention FLOPs; $512\times512$ saves less than two points more, even at its best offload share, but needs three times the laser power, so we keep $256\times256$ as the design point. More peak throughput adds little, because weights stream over the 128\,GB/s die-to-die link and the array cannot absorb small kernels and communication.
The gain grows with the prefill share: without a prefix cache it reaches $-25\%$, and at 16k input tokens $-42\%$.
Decode gains nothing: each step re-reads the offloaded weights over that link.
Two inputs bound the gain. The first is circuit efficiency: increasing per-channel power to $10\times$ reduces the $256\times256$ core's TOPS/W from 72 to 9 and the gain from $-16\%$ to $-14\%$; at $50\times$, where TOPS/W is 1.7 versus 1.55 for the GPU (FP8 peak over per-GPU server power), the gain is still $-7\%$.
The second is the laser: we assume \$200 per watt of optical output, and at the \$2,500 per watt of single packaged modules the gain is still $-13\%$; because each added bit of precision roughly triples laser power, at 6 bits the $256\times256$ array still yields $-14\%$.
In our model, optical offload thus pays where prefill compute binds, and its gain shrinks as circuit and laser efficiency fall toward the GPU's.

\smallskip\noindent\textbf{CXL memory pooling.}
Every prefix-cache miss forces a recomputation of the prefill. A CXL memory pool extends cache capacity at a low cost per gigabyte; we model the hit rate as rising linearly with pool capacity, from the existing disk-cache hit rate to a maximum reached when the pool and the SSD together hold the KV of all requests in a reuse window.
The baseline already caches prefixes on SSD (56.3\% of input tokens hit~\cite{deepseek2025day6,deepseek2026deepinfer}); the pool sits between HBM and SSD~\cite{sun2023demystify,meta2026vistara} with the SSD behind it, so the two capacities add. The model credits the pool only with the additional hits and not with faster restoration. A session's KV stays in the pool of its home rack, and we take the worst case in which every pool load comes from another rack, at the GPU's network bandwidth (50\,GB/s) rather than the 64\,GB/s host link; at a quarter of that bandwidth the saving changes by less than one point. Decode KV overflow and PNM stay within the rack. Contention with all-to-all traffic, network latency, and switch cost are not modeled.
We assume a maximum hit rate of 0.85 and a 300\,s reuse window; neither is published for this workload. The maximum hit rate determines the gain: at 32k input, the optimal pool changes cost by $-46\%$; at maximum hit rates of 0.75 and 0.95 the change is $-28\%$ and $-65\%$.
Pool cost is the DRAM price per gigabyte (\$40 for new DDR5, \$9 for new DDR4, and about \$0 for retired DDR4~\cite{meta2026vistara}, the default) plus a \$100 controller per CXL port, an assumption that favors the extension.

\begin{figure}[!htbp]\centering
\includegraphics[width=0.52\textwidth]{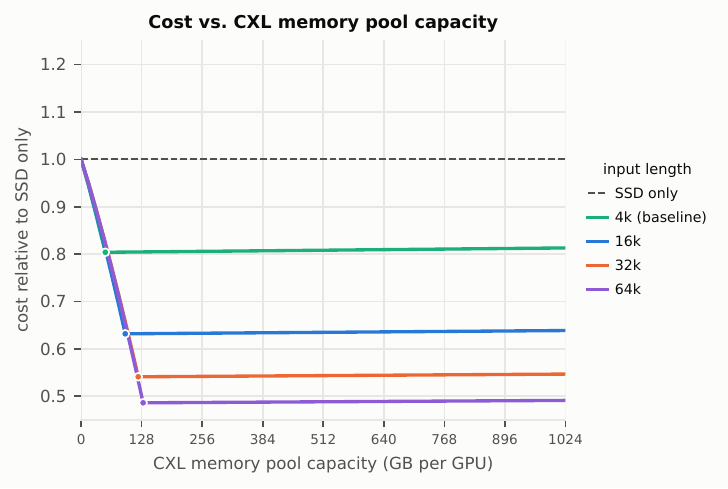}
\caption{Cost relative to no pool versus CXL memory pool capacity per GPU, for four input lengths. The dashed line marks the system with disk cache only; dots mark the minima.}\label{fig:cxl}
\end{figure}

Cost is U-shaped in pool capacity (Fig.~\ref{fig:cxl}). At 32k input tokens, our primary case for multi-turn sessions, the working set is 358\,GB per GPU, an upper bound; the SSD already covers 66\%, and a pool of 121\,GB per GPU on retired DDR4 covers the remainder and reduces cost from \$4.11 to \$2.23 ($-46\%$).
The saving grows with input length: at the baseline's 4,383 input tokens, a 51\,GB-per-GPU pool yields $-20\%$ (from \$0.456).
The memory medium sets the saving and the payback: at the optimum, the saving weakens to $-44\%$ and $-39\%$ on new DDR4 and new DDR5, with payback periods of 6 and 27 weeks versus under one week for retired DDR4 at DeepSeek-R1's early-2025 list prices. Where a cache hit is priced at a few percent of a miss~\cite{deepseekpricing2026}, additional hits reduce gross margin and the pool fails to pay back.
The same memory can hold decode KV overflow where memory limits batch size: on a decode-heavy workload of 8k input and 8k output tokens with sparse attention reading 20\% of KV pages, a 128\,GB new-DDR5 pool with 15\% as cache and the remainder as overflow yields $-26\%$, whereas cache alone achieves at best $-6\%$.
Overflow does not help where latency rather than memory limits the batch size, as on the baseline.
The pool thus pays where cache capacity binds, and its threshold is the price of the memory medium.

\smallskip\noindent\textbf{Processing-near-memory (PNM).}
KV that overflows HBM into the pool must cross a bandwidth-limited link each decode step. PNM computes attention beside the pool memory and returns only the result~\cite{park2024cxlpnm,park2024attacc}; we model a block inside the pool controller~\cite{so2025ocp} that shares the pool's ports and DDR channels, so the step time includes the greater of its KV-read and compute times, and the processor is priced into the pool.
We add PNM to the CXL configuration (new DDR5) as a 16-core block costing \$50 per controller and drawing 95\,W~\cite{so2025ocp}, with 8 DDR5-8800 channels; compute beyond the block is priced at the block's own rate, about \$60 per TFLOPS (\$50 for 0.8 TFLOPS); at the H800 rate (\$30 per TFLOPS), an optimistic bound, the savings at $h=0.75$ and $0.5$ rise to $17\%$ and $13\%$.
The workload is 8k input and 8k output tokens with a 100\,ms limit and sparse attention reading 20\% of the pages, an assumption made so that decode has KV to read from the pool.
How many of these reads HBM serves is set by a placement parameter $h$: $h=1$, the default, keeps the most-read pages in HBM as far as they fit (an oracle), $h=0$ places pages at random, and values between interpolate linearly. At each $h$ we re-optimize the pool with and without PNM.

\begin{figure}[!htbp]\centering
\includegraphics[width=0.94\textwidth]{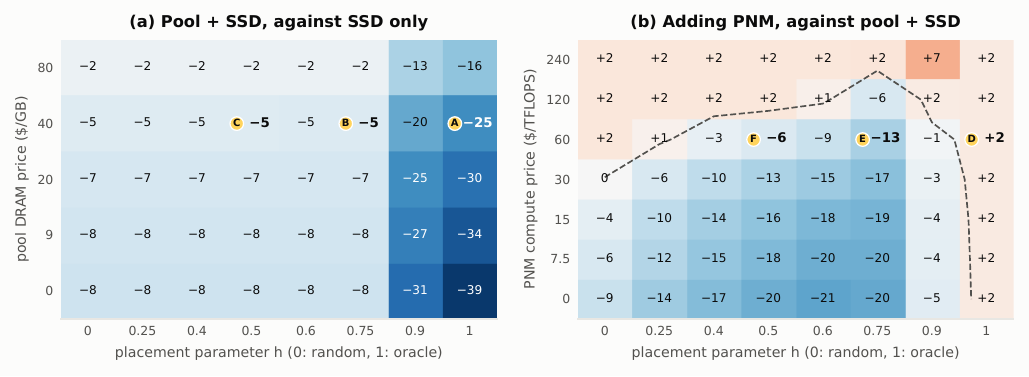}
\caption{CXL memory pool and PNM against the placement parameter $h$. (a) Cost with the best pool, backed by the SSD cache, relative to SSD only, against the pool's DRAM price. (b) Change in cost from adding PNM to that configuration, against the price of PNM compute; negative values favor PNM, and the dashed contour is break-even. Points A--F, quoted in the text, lie on the default assumptions: new DDR5 at \$40 per gigabyte in (a) and compute at the block's own rate, about \$60 per TFLOPS, in (b).}\label{fig:be}
\end{figure}

With new DDR5 (\$40 per gigabyte), adding the pool in front of the SSD saves $25\%$ at $h=1$ (Fig.~\ref{fig:be}, point~A), and PNM, with little pool traffic to remove, raises cost by $2\%$ (D).
At $h=0.75$ and $0.5$ the pool saves only $5\%$ (B, C), and PNM lowers the cost of the pool-plus-SSD configuration by a further $13\%$ (E) and $6\%$ (F).
PNM does not help prefill, which is compute-bound matrix work far beyond the block's cores.

At \$60 per TFLOPS, PNM ceases to pay above $h\approx0.91$; at $h=0.5$ and $0.75$ it stops paying above approximately \$90 and \$186 per TFLOPS.
Against a published demonstration~\cite{so2025ocp} with five 200\,GB/s PNM modules per GPU, the model reproduces the reported $3.35\times$ speedup as $3.04\times$ without any fitted parameter; with the DDR bandwidth of a single 8-channel module, the speedup falls to $1.51\times$.
PNM therefore pays where much of the KV read per step comes from the pool, and its threshold is a pool bandwidth of about 1\,TB/s per GPU, which the DDR channels of a single module do not supply.

\FloatBarrier
\section{Interactive Web Application}\label{sec:brief-app}
\begin{figure}[!htbp]\centering
{\setlength{\fboxsep}{0pt}\setlength{\fboxrule}{0.4pt}\fcolorbox{black!35}{white}{\includegraphics[width=0.82\textwidth]{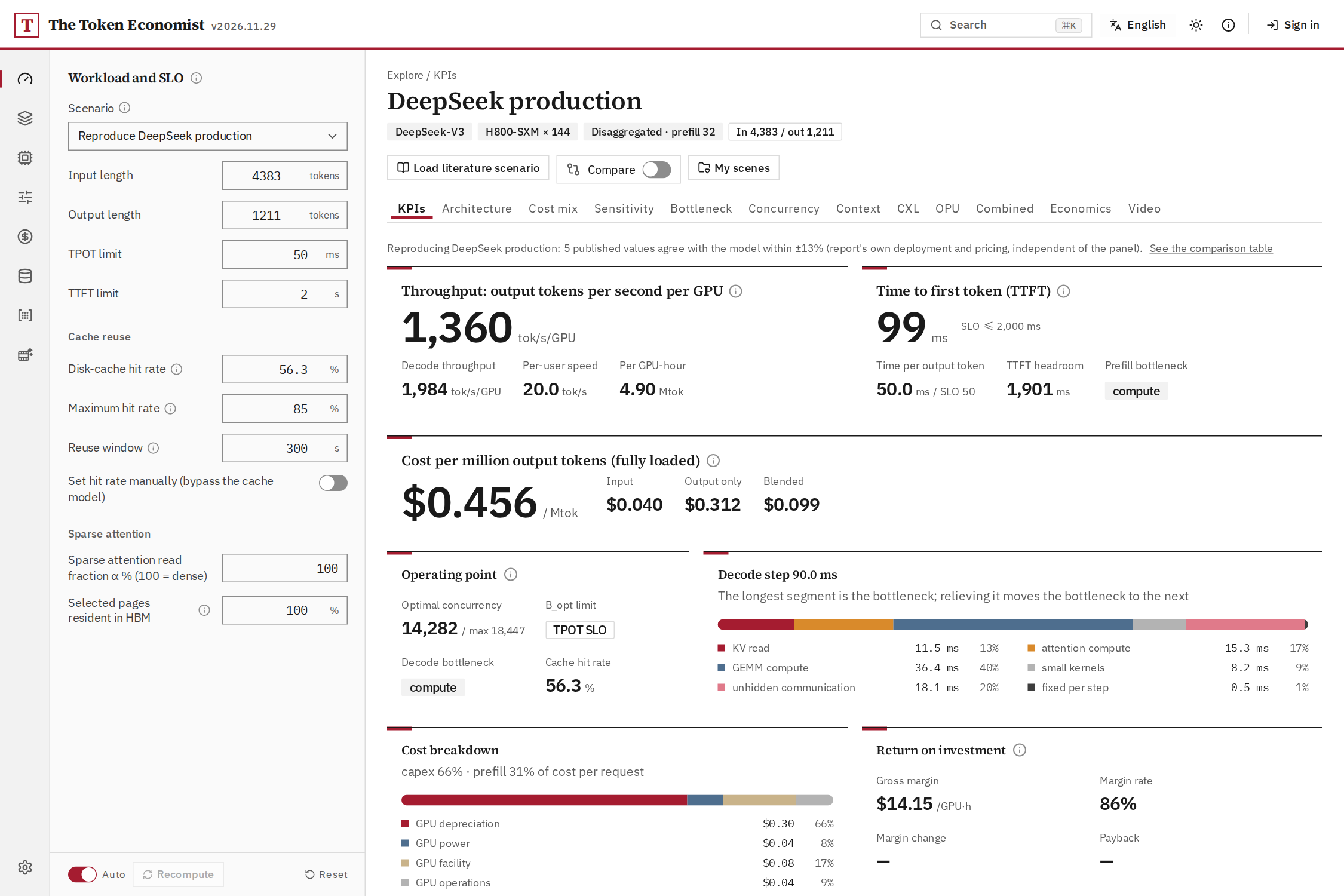}}}
\caption{The web application reproducing the DeepSeek-V3 production deployment. Inputs are on the left; agreement with published values, throughput, time to first token, and cost are on the right.}\label{fig:app}
\end{figure}

The model is also available as a web application (Fig.~\ref{fig:app}) built on the same code that generates this paper's results.

Presets load the DeepSeek-V3/R1 production deployment (displaying its agreement with published values) and configurations from other published studies, including Splitwise~\cite{patel2024splitwise}, Mooncake~\cite{qin2025mooncake}, and SGLang~\cite{zheng2024sglang}.
In free-exploration mode, every model, hardware, deployment, workload, extension, and cost parameter can be changed, and the results are recomputed.
Separate views display throughput, latency, and cost; system structure and bottlenecks; sensitivity to concurrency, request length, and input prices; cost breakdown; CXL and optical extensions, individually and combined; and gross margin and payback.
Any configuration can be set as the baseline against which later changes are compared.

\section{Conclusion}
We derived cost per token for LLM inference from engineering relations in a single model spanning the architecture, system, and hardware layers, validated it against DeepSeek-V3/R1's production deployment, and used it to compare three hardware extensions on the DeepSeek baseline, with a sparse-attention workload for PNM.
Three findings emerge.
First, cost per token is a capital-utilization problem before it is a hardware problem: at the baseline, utilization, GPU price, and service life move cost as much as most hardware levers, and the largest savings come from filling capacity through concurrency, prefix caching, and sizing prefill to demand (Section~\ref{sec:brief-sens}).
Second, no extension pays everywhere. The workload's context length and concurrency decide which step-time term binds, and an extension saves only when it relieves that term: optical offload when prefill compute binds, the CXL memory pool when cache capacity binds, and PNM when decode must read selected KV pages from the pool (Section~\ref{sec:brief-tech}).
Third, each saving rests on a device parameter with a threshold: the optical unit's circuit efficiency, the pool's memory price, and the memory bandwidth available to the PNM processor. A natural extension is to enable them together and size them jointly, since they can act on overlapping parts of the step time.
The case studies state the assumptions on which these results rest: for optical offload, the laser price, the array precision, and source arrays not yet demonstrated at 50\,GHz; for the CXL memory pool, the maximum hit rate and the token prices that set the payback; for PNM, device parameters taken from a single vendor demonstration.

The model covers LLM inference serving on GPU clusters; it derives cost per token rather than per completed task, its prices and utilization are assumptions, and the extensions are evaluated on one baseline deployment and one sparse-attention workload.
Three steps would tighten the model: modeling contention among extensions on the shared CXL link, validating against production deployments beyond DeepSeek's, and substituting measured device parameters once the hardware exists.
Carrying the results up to the two outcomes of Fig.~\ref{fig:loop} requires what this paper does not estimate: the token share of a task's AI cost, the pass-through of cost to price, the response of demand and adoption beyond the short run, the variation of tokens per task, and the movement of cost with scale and learning.

\bibliographystyle{IEEEtran}
\bibliography{references}
\end{document}

%% file: tab-lit.tex
\begin{table}[H]\centering\footnotesize
\caption{Published results on individual mechanisms against the model}\label{tab:brief-lit}
\begin{threeparttable}
\begin{tabular}{@{}llcllr@{}}
\toprule
Result & Source & Layer & Published & Model & Factor \\
\midrule
MLA KV-cache size & DeepSeek-AI (2024)~\cite{deepseekv2_2024} & A & $-93.3\%$ & $-97.8\%$ & 3.0 \\
MLA max.\ throughput & DeepSeek-AI (2024)~\cite{deepseekv2_2024} & A & $5.76\times$ & $6.8\times$ & 1.2 \\
KIVI 2-bit, batch limit & Liu et al.\ (2024)~\cite{liu2024kivi} & A & $4\times$ & $8.0\times$ & 2.3 \\
KIVI 2-bit, throughput & Liu et al.\ (2024)~\cite{liu2024kivi} & A & $2.35$--$3.47\times$ & $3.42\times$ & 1.0 \\
KVQuant, 1M context on one GPU & Hooper et al.\ (2024)~\cite{hooper2024kvquant} & A & feasible & 3-bit: 2 seqs & --- \\
GQA KV size$^{\dagger}$ & Ainslie et al.\ (2023)~\cite{ainslie2023gqa} & A & $1/8$ & $1/8$ & 1.0 \\
GQA concurrency & Ainslie et al.\ (2023)~\cite{ainslie2023gqa} & A & (derived) & $8.0\times$ & --- \\
Latency vs.\ parameters, exponent & Erdil (2025)~\cite{erdil2025inference} & A & $0.5$ & $0.43$ & 1.2 \\
\addlinespace[3pt]
PD disaggregation, 50 ms SLO & Patel et al.\ (2024)~\cite{patel2024splitwise} & S & $1.4\times$ & $1.02\times$ & 19 \\
PD disaggregation, 20 ms SLO & Zhong et al.\ (2024)~\cite{zhong2024distserve} & S & $7.4\times$ goodput & $1.05\times$ & 118 \\
KV pooling throughput & Qin et al.\ (2025)~\cite{qin2025mooncake} & S & $+75\%$; sim.\ $+525\%$ & $+78\%$; $+177\%$ & 3.0 \\
\addlinespace[3pt]
CXL prefix cache, prefill GPUs$^{\dagger}$ & Tang et al.\ (2024)~\cite{tang2024cxlkvcache} & H & $-87\%$ & $-90\%$ & 1.3 \\
TTFT, CXL vs.\ RDMA & Yang et al.\ (2026)~\cite{yang2026beluga} & H & $-89.6\%$ & $-90\%$ to $-61\%$ & 1.1 \\
Latency vs.\ bandwidth, exponent & Erdil (2025)~\cite{erdil2025inference} & H & $-1/3$ & $-0.64$ & 1.9 \\
\bottomrule
\end{tabular}
\begin{tablenotes}[para,flushleft]\footnotesize
\item Layer: A architecture, S system, H hardware. Factor: the larger of model/published and published/model on the compared quantity (for reductions, the remaining share; for gains, the increment over $1\times$ or $0\%$); --- where the paper gives no number. $\dagger$: fixed by an assumption or by construction, not counted as a test.
\end{tablenotes}
\end{threeparttable}
\end{table}

%% file: main.bbl
\begin{thebibliography}{10}
\providecommand{\url}[1]{#1}
\csname url@samestyle\endcsname
\providecommand{\newblock}{\relax}
\providecommand{\bibinfo}[2]{#2}
\providecommand{\BIBentrySTDinterwordspacing}{\spaceskip=0pt\relax}
\providecommand{\BIBentryALTinterwordstretchfactor}{4}
\providecommand{\BIBentryALTinterwordspacing}{\spaceskip=\fontdimen2\font plus
\BIBentryALTinterwordstretchfactor\fontdimen3\font minus
  \fontdimen4\font\relax}
\providecommand{\BIBforeignlanguage}[2]{{%
\expandafter\ifx\csname l@#1\endcsname\relax
\typeout{** WARNING: IEEEtran.bst: No hyphenation pattern has been}%
\typeout{** loaded for the language `#1'. Using the pattern for}%
\typeout{** the default language instead.}%
\else
\language=\csname l@#1\endcsname
\fi
#2}}
\providecommand{\BIBdecl}{\relax}
\BIBdecl

\bibitem{filippucci2024oecd}
F.~Filippucci, P.~Gal, and M.~Schief, ``Miracle or myth? assessing the
  macroeconomic productivity gains from artificial intelligence,'' OECD, OECD
  Artificial Intelligence Papers~29, 2024.

\bibitem{weyl2013passthrough}
E.~G. Weyl and M.~Fabinger, ``Pass-through as an economic tool: Principles of
  incidence under imperfect competition,'' \emph{Journal of Political Economy},
  vol. 121, no.~3, pp. 528--583, 2013.

\bibitem{demirer2026jep}
M.~Demirer, A.~Fradkin, and N.~Tadelis, ``The emerging market for intelligence:
  How firms buy and sell {AI},'' \emph{Journal of Economic Perspectives},
  vol.~40, no.~3, pp. 23--46, 2026.

\bibitem{chenery1949engineering}
H.~B. Chenery, ``Engineering production functions,'' \emph{The Quarterly
  Journal of Economics}, vol.~63, no.~4, pp. 507--531, 1949.

\bibitem{erol2025costofpass}
M.~H. Erol, B.~El, M.~Suzgun, M.~Yuksekgonul, and J.~Zou, ``Cost-of-pass: An
  economic framework for evaluating language models,'' \emph{arXiv preprint
  arXiv:2504.13359}, 2025.

\bibitem{horowitz2014energy}
M.~Horowitz, ``Computing's energy problem (and what we can do about it),'' in
  \emph{IEEE International Solid-State Circuits Conference (ISSCC)}, 2014, pp.
  10--14.

\bibitem{hennessy2019goldenage}
J.~L. Hennessy and D.~A. Patterson, ``A new golden age for computer
  architecture,'' \emph{Communications of the ACM}, vol.~62, no.~2, pp. 48--60,
  2019.

\bibitem{ma2026llmhardware}
X.~Ma and D.~Patterson, ``Challenges and research directions for large language
  model inference hardware,'' \emph{IEEE Computer}, 2026, arXiv:2601.05047,
  doi:10.1109/MC.2026.3652916.

\bibitem{zheng2024sglang}
L.~Zheng, L.~Yin, Z.~Xie, C.~Sun, J.~Huang, C.~H. Yu, S.~Cao, C.~Kozyrakis,
  I.~Stoica, J.~E. Gonzalez, C.~Barrett, and Y.~Sheng, ``{SGLang}: Efficient
  execution of structured language model programs,'' in \emph{Advances in
  Neural Information Processing Systems (NeurIPS)}, 2024, arXiv:2312.07104.

\bibitem{qin2025mooncake}
Qin, Zhang \emph{et~al.}, ``Mooncake: A kvcache-centric disaggregated
  architecture for llm serving,'' in \emph{FAST}, 2025, arXiv:2407.00079, Best
  Paper.

\bibitem{yuan2024llmviewer}
Z.~Yuan, Y.~Shang, Y.~Zhou, Z.~Dong, Z.~Zhou, C.~Xue, B.~Wu, Z.~Li, Q.~Gu,
  Y.~J. Lee, Y.~Yan, B.~Chen, G.~Sun, and K.~Keutzer, ``{LLM} inference
  unveiled: Survey and roofline model insights,'' 2024, arXiv:2402.16363.

\bibitem{zhang2024llmcompass}
H.~Zhang, A.~Ning, R.~B. Prabhakar, and D.~Wentzlaff, ``{LLMCompass}: Enabling
  efficient hardware design for large language model inference,'' in
  \emph{Proceedings of the 51st Annual International Symposium on Computer
  Architecture (ISCA)}, 2024, pp. 1080--1096.

\bibitem{deepseek2025day6}
{DeepSeek-AI}, ``{DeepSeek-V3/R1} inference system overview,'' 2025,
  open-infra-index, Day 6.

\bibitem{erdil2025inference}
E.~Erdil, ``Inference economics of language models,'' \emph{arXiv preprint
  arXiv:2506.04645}, 2025.

\bibitem{guo2025syscost}
W.~Guo, J.~Kundu, U.~Tos, W.~Kong, G.~Sisto, T.~Evenblij, and M.~Perumkunnil,
  ``System-performance and cost modeling of large language model training and
  inference,'' 2025, arXiv:2507.02456.

\bibitem{kim2025tcofp8}
J.~Kim, J.~Lee, G.~Park, B.~Kim, S.~J. Kwon, D.~Lee, and Y.~Lee, ``An inquiry
  into datacenter {TCO} for {LLM} inference with {FP8},'' 2025,
  arXiv:2502.01070.

\bibitem{cho2026llmservingsim2}
J.~Cho, H.~Choi, G.~Heo, and J.~Park, ``{LLMServingSim} 2.0: A unified
  simulator for heterogeneous and disaggregated {LLM} serving infrastructure,''
  2026, arXiv:2602.23036.

\bibitem{yang2026uni3sim}
X.~Yang, Y.~Zhu, Y.~Xue, Z.~Li, X.~Li, B.~Wu, W.~Li, Q.~Mao, B.~Li, X.~Chen,
  G.~Dai, Z.~Zhu, H.~Yang, Y.~Xie, Z.~Zhu, and Y.~Wang, ``When kernel meets
  system: Chip-to-system modeling across {AI} hardware for {LLM} serving,''
  \emph{IEEE Computer Architecture Letters}, 2026.

\bibitem{xu2024taichi}
Z.~Xu, T.~Zhou, M.~Ma, C.~Deng, Q.~Dai, and L.~Fang, ``Large-scale photonic
  chiplet {Taichi} empowers 160-{TOPS/W} artificial general intelligence,''
  \emph{Science}, vol. 384, no. 6692, pp. 202--209, 2024.

\bibitem{anderson2024opticaltransformers}
M.~G. Anderson, S.-Y. Ma, T.~Wang, L.~G. Wright, and P.~L. McMahon, ``Optical
  transformers,'' \emph{Transactions on Machine Learning Research}, 2024,
  arXiv:2302.10360.

\bibitem{zhu2024lightening}
H.~Zhu, J.~Gu, H.~Wang, Z.~Jiang, Z.~Zhang, R.~Tang, C.~Feng, S.~Han, R.~T.
  Chen, and D.~Z. Pan, ``Lightening-transformer: A dynamically-operated
  optically-interconnected photonic transformer accelerator,'' in \emph{IEEE
  International Symposium on High-Performance Computer Architecture (HPCA)},
  2024, pp. 686--703.

\bibitem{tomich2025lightcode}
R.~Tomich, Z.~Zhong, and D.~Englund, ``{LightCode}: Compiling {LLM} inference
  for photonic-electronic systems,'' 2025, arXiv:2509.16443.

\bibitem{sun2023demystify}
Y.~Sun, Y.~Yuan, Z.~Yu, R.~Kuper, C.~Song, J.~Huang, H.~Ji, S.~Agarwal, J.~Lou,
  I.~Jeong, R.~Wang, J.~H. Ahn, T.~Xu, and N.~S. Kim, ``Demystifying {CXL}
  memory with genuine {CXL}-ready systems and devices,'' in \emph{Proceedings
  of the 56th Annual IEEE/ACM International Symposium on Microarchitecture
  (MICRO)}, 2023, pp. 105--121.

\bibitem{li2023pond}
H.~Li, D.~S. Berger, L.~Hsu, D.~Ernst, P.~Zardoshti, S.~Novakovic, M.~Shah,
  S.~Rajadnya, S.~Lee, I.~Agarwal, M.~D. Hill, M.~Fontoura, and R.~Bianchini,
  ``Pond: {CXL}-based memory pooling systems for cloud platforms,'' in
  \emph{Proceedings of the 28th ACM International Conference on Architectural
  Support for Programming Languages and Operating Systems (ASPLOS)}, 2023, pp.
  574--587.

\bibitem{tang2024cxlkvcache}
Y.~Tang, R.~Cheng, P.~Zhou, T.~Liu, F.~Liu, W.~Tang, K.~Bae, J.~Chen, W.~Xiang,
  and R.~Shi, ``Exploring {CXL}-based {KV} cache storage for {LLM} serving,''
  in \emph{NeurIPS 2024 Workshop on Machine Learning for Systems}, 2024.

\bibitem{yang2026beluga}
Yang, Li \emph{et~al.}, ``Beluga: A cxl-based memory architecture for scalable
  and efficient llm kvcache management,'' in \emph{SIGMOD}, 2026,
  arXiv:2511.20172.

\bibitem{park2024attacc}
J.~Park, J.~Choi, K.~Kyung, M.~J. Kim, Y.~Kwon, N.~S. Kim, and J.~H. Ahn,
  ``{AttAcc!} unleashing the power of {PIM} for batched transformer-based
  generative model inference,'' in \emph{Proceedings of the 29th ACM
  International Conference on Architectural Support for Programming Languages
  and Operating Systems (ASPLOS)}, 2024, pp. 103--119.

\bibitem{kim2025pnm1m}
D.~Kim, M.~Lee, J.~Kim, H.~Kwon, H.~Jeong, S.-S. Park, M.~Yoon, S.-D. Roh,
  Y.~Kwon, J.~So, and J.~Choi, ``Scalable processing-near-memory for 1m-token
  {LLM} inference: {CXL}-enabled {KV}-cache management beyond {GPU} limits,''
  \emph{arXiv preprint arXiv:2511.00321}, 2025.

\bibitem{park2024cxlpnm}
S.-S. Park, K.~Kim, J.~So, J.~Jung, J.~Lee, K.~Woo, N.~Kim, Y.~Lee, H.~Kim,
  Y.~Kwon, J.~Kim, J.~Lee, Y.~Cho, Y.~Tai, J.~Cho, H.~Song, J.~H. Ahn, and
  N.~S. Kim, ``An {LPDDR}-based {CXL-PNM} platform for {TCO}-efficient
  inference of transformer-based large language models,'' in \emph{IEEE
  International Symposium on High-Performance Computer Architecture (HPCA)},
  2024, pp. 970--982.

\bibitem{gu2025cent}
Y.~Gu, A.~Khadem, S.~Umesh, N.~Liang, X.~Servot, O.~Mutlu, R.~Iyer, and R.~Das,
  ``{PIM} is all you need: A {CXL}-enabled {GPU}-free system for large language
  model inference,'' in \emph{ASPLOS}, 2025, pp. 862--881, arXiv:2502.07578.

\bibitem{shen2017nanophotonic}
Y.~Shen, N.~C. Harris, S.~Skirlo, M.~Prabhu, T.~Baehr-Jones, M.~Hochberg,
  X.~Sun, S.~Zhao, H.~Larochelle, D.~Englund, and M.~Solja{\v{c}}i{\'c}, ``Deep
  learning with coherent nanophotonic circuits,'' \emph{Nature Photonics},
  vol.~11, no.~7, pp. 441--446, 2017.

\bibitem{ahmed2025universal}
S.~R. Ahmed, R.~Baghdadi, M.~Bernadskiy, N.~Bowman, R.~Braid \emph{et~al.},
  ``Universal photonic artificial intelligence acceleration,'' \emph{Nature},
  vol. 640, no. 8058, pp. 368--374, 2025.

\bibitem{zhao2025deepseekv3hw}
Zhao \emph{et~al.}, ``Insights into deepseek-v3: Scaling challenges and
  reflections on hardware for {AI} architectures,'' in \emph{ISCA}, 2025,
  arXiv:2505.09343.

\bibitem{jorgenson1963capital}
D.~W. Jorgenson, ``Capital theory and investment behavior,'' \emph{American
  Economic Review}, vol.~53, no.~2, pp. 247--259, 1963.

\bibitem{kwon2023vllm}
W.~Kwon, Z.~Li, S.~Zhuang, Y.~Sheng, L.~Zheng, C.~H. Yu, J.~E. Gonzalez,
  H.~Zhang, and I.~Stoica, ``Efficient memory management for large language
  model serving with {PagedAttention},'' in \emph{Proceedings of the 29th
  Symposium on Operating Systems Principles (SOSP)}, 2023, pp. 611--626.

\bibitem{pope2023scaling}
R.~Pope, S.~Douglas, A.~Chowdhery, J.~Devlin, J.~Bradbury, J.~Heek, K.~Xiao,
  S.~Agrawal, and J.~Dean, ``Efficiently scaling transformer inference,'' in
  \emph{Proceedings of Machine Learning and Systems (MLSys)}, 2023,
  arXiv:2211.05102.

\bibitem{zhong2024distserve}
Y.~Zhong, S.~Liu, J.~Chen, J.~Hu, Y.~Zhu, X.~Liu, X.~Jin, and H.~Zhang,
  ``{DistServe}: Disaggregating prefill and decoding for goodput-optimized
  large language model serving,'' in \emph{18th USENIX Symposium on Operating
  Systems Design and Implementation (OSDI)}, 2024, arXiv:2401.09670.

\bibitem{deepseekv3_2024}
{DeepSeek-AI}, ``{DeepSeek-V3} technical report,'' \emph{arXiv preprint
  arXiv:2412.19437}, 2024.

\bibitem{deepseekprofile2025}
------, ``Profiling data in {DeepSeek} infra,''
  \url{https://github.com/deepseek-ai/profile-data}, 2025.

\bibitem{deepseekv2_2024}
------, ``Deepseek-v2: A strong, economical, and efficient mixture-of-experts
  language model,'' \emph{arXiv preprint arXiv:2405.04434}, 2024.

\bibitem{liu2024kivi}
Liu \emph{et~al.}, ``{KIVI}: A tuning-free asymmetric 2bit quantization for
  {KV} cache,'' in \emph{ICML}, 2024, arXiv:2402.02750.

\bibitem{hooper2024kvquant}
Hooper \emph{et~al.}, ``{KVQuant}: Towards 10 million context length {LLM}
  inference with {KV} cache quantization,'' in \emph{NeurIPS}, 2024,
  arXiv:2401.18079.

\bibitem{ainslie2023gqa}
Ainslie \emph{et~al.}, ``{GQA}: Training generalized multi-query transformer
  models from multi-head checkpoints,'' in \emph{EMNLP}, 2023,
  arXiv:2305.13245.

\bibitem{patel2024splitwise}
Patel \emph{et~al.}, ``Splitwise: Efficient generative llm inference using
  phase splitting,'' in \emph{ISCA}, 2024, arXiv:2311.18677.

\bibitem{manne1961capacity}
A.~S. Manne, ``Capacity expansion and probabilistic growth,''
  \emph{Econometrica}, vol.~29, no.~4, pp. 632--649, 1961.

\bibitem{stigler1958scale}
G.~J. Stigler, ``The economies of scale,'' \emph{The Journal of Law and
  Economics}, vol.~1, pp. 54--71, 1958.

\bibitem{qi2025dwdm}
N.~Qi, Q.~Ma, A.~Li, M.~Zhu, R.~Wu, Y.~Xiong \emph{et~al.}, ``A monolithically
  integrated {DWDM} si-photonics transceiver for chiplet optical {I/O},''
  \emph{IEEE Journal of Solid-State Circuits}, vol.~60, no.~10, pp. 3613--3625,
  2025.

\bibitem{caragiulo2020dacsurvey}
P.~Caragiulo, C.~Daigle, and B.~Murmann, ``{DAC} performance survey
  1996--2020,'' \url{https://github.com/pietro-caragiulo/survey-DAC}, 2020.

\bibitem{vaskasi2022wallplug}
J.~R. Vaskasi, N.~Singh, J.~Van~Kerrebrouck, J.~Bauwelinck, G.~Roelkens, and
  G.~Morthier, ``High wall-plug efficiency and narrow linewidth
  {III-V}-on-silicon {C}-band {DFB} laser diodes,'' \emph{Optics Express},
  vol.~30, no.~15, pp. 27\,983--27\,992, 2022.

\bibitem{deepseek2026deepinfer}
{DeepSeek-AI}, ``{DeepSeek V4.1 Flash} inference deployment {Q\&A},'' 2026,
  deepInfer repository, doc/inference\_deployment\_qa.md.

\bibitem{meta2026vistara}
Gholkar \emph{et~al.}, ``Vistara: Making {CXL} real---full path from {ASIC}
  design and {OS} support to hyperscale deployment,'' in \emph{ISCA}, 2026,
  {Meta Platforms}; camera-ready PDF, {ISCA}'26.

\bibitem{deepseekpricing2026}
{DeepSeek}, ``Models and pricing,''
  \url{https://api-docs.deepseek.com/quick_start/pricing}, 2026, accessed 27
  November 2026.

\bibitem{so2025ocp}
J.~So, K.~Park, H.~Kim, J.~Jiang, and A.~Rahman, ``Disaggregated {CXL} memory
  architecture for agentic {AI}: Dynamic pooling, sharing, and {PNM}
  offloading,'' {Open Compute Project} presentation (Samsung, XCENA,
  Tensormesh, Marvell), 2025.

\end{thebibliography}
